\documentclass[twocolumn,english,aps,prb,twocolum,superscriptaddress,amsmath,amssymb,floatfix,superscriptaddress,footinbib]{revtex4-2}

\usepackage{amsmath,amsfonts,amssymb}
\usepackage[english]{babel}
\usepackage{booktabs}
\usepackage[markup=blue authormarkupposition=left]{changes}
\usepackage{color}
\usepackage[T1]{fontenc}
\usepackage[colorlinks=true,citecolor=blue,linkcolor=magenta]{hyperref}
\usepackage[utf8]{inputenc}
\usepackage{epstopdf}
\usepackage{graphicx}
\usepackage{mhchem}
\usepackage{physics}
\usepackage{siunitx}
\usepackage{soul}
\usepackage{upgreek}
\usepackage{url}

\graphicspath{{./Figures/}}

\newcommand{\PKU}{School of Physics, Peking University, Beijing,
100871, China}
\newcommand{\IQA}{International Quantum Academy, Shenzhen, 518048, China}
\newcommand{\SZU}{Shenzhen University, Shenzhen, 518060, China}

\begin{document}

\title{Photonic-chip-enabled computational aberration correction for high-performance electron spectroscopy}

\author{Chenyu~Guo}
\affiliation{\PKU}
\affiliation{\IQA}

\author{Jian~Li}
\affiliation{\IQA}
\affiliation{\SZU}

\author{Ting~Lei}
\affiliation{\SZU}

\author{Peng~Gao}
\email[]{pgao@pku.edu.cn}
\affiliation{\PKU}

\author{Yujia~Yang}
\email[]{yangyujia@iqasz.cn}
\affiliation{\IQA}

\maketitle

\noindent\textbf{
Computational methods are reshaping microscopy by extracting information beyond conventional imaging and correcting instrumental imperfections after acquisition~\cite{miaoComputationalMicroscopyCoherent2025}. In electron microscopy, four-dimensional scanning transmission electron microscopy and computational reconstruction techniques such as ptychography have enabled quantitative phase imaging, retrospective aberration correction and resolution beyond conventional limits~\cite{ophusFourDimensionalScanningTransmission2019,jiangElectronPtychography2D2018,chenElectronPtychographyAchieves2021}. Electron spectroscopy complements imaging by probing the chemical, electronic, vibrational and optical properties of matter at nanometer-to-atomic scales~\cite{browningAtomicresolutionChemicalAnalysis1993,krivanekVibrationalSpectroscopyElectron2014,hageNanoscaleMomentumresolvedVibrational2018,nelayahMappingSurfacePlasmons2007}. Yet high-performance electron spectrometers still rely heavily on increasingly sophisticated electron optics to suppress aberrations before detection. Here we introduce optically referenced computational electron spectroscopy, in which a photonic-chip microresonator imprints a comb of precisely spaced photon sidebands onto the electron beam, providing a frequency-referenced energy ruler for computational calibration and aberration correction. With only 9~$\mu$W of optical input power, the proposed scheme generates about 125 reference sidebands, with an energy span that can be extended by increasing the optical power. Applied to a $90^\circ$ homogeneous-field magnetic sector without multipole aberration correctors, the approach suppresses electronvolt-scale spectral distortions, reducing residual contributions of modeled aberrations to a few millielectronvolts. We further demonstrate the recovery of spectral features across both low-loss and core-loss regimes, highlighting the versatility of the computational correction framework. By transferring spectrometer calibration and aberration correction from complex electron-optical hardware to a photonic and computational framework, our approach establishes a new architecture for high-performance electron spectrometers, with the potential to make nanoscale chemical, vibrational and optical spectroscopy more precise and broadly accessible.
}

 

\begin{figure*}[ht]
\centering
\includegraphics[width=\textwidth]{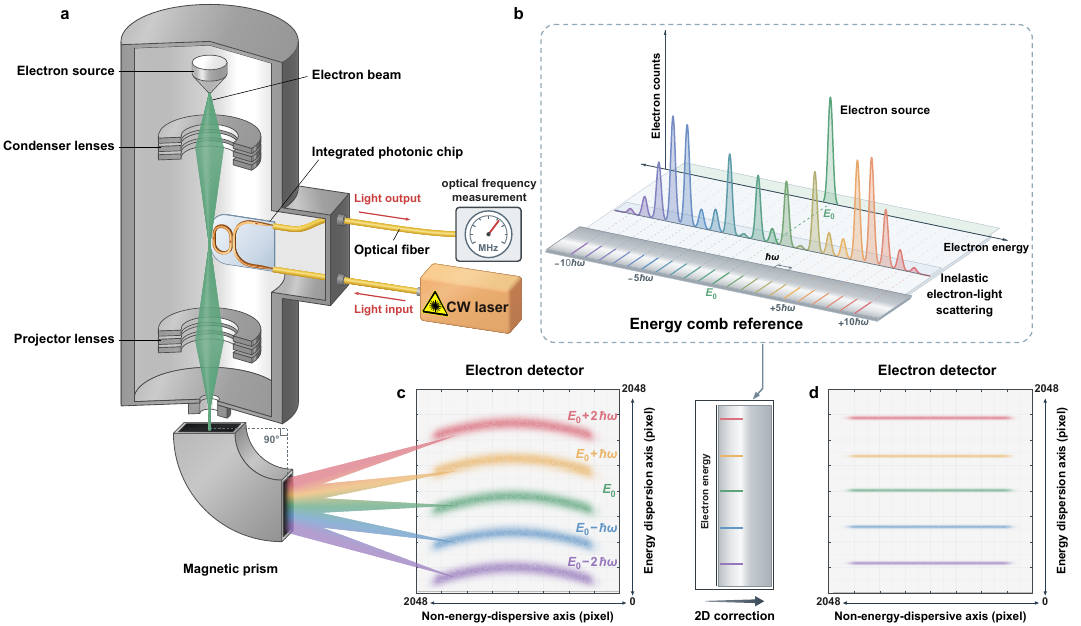}
\caption{\textbf{Principle of computational aberration correction and calibration of a post-column TEM-EELS spectrometer.}
\textbf{a}, Schematic of the proposed configuration. A continuous-wave (CW) laser drives an integrated photonic chip inside a transmission electron microscope (TEM). The optical near field of a chip-based microresonator modulates the electron energy distribution, and a magnetic prism disperses the electrons onto a two-dimensional pixelated electron detector.
\textbf{b}, Electron energy spectrum after the optical modulation. Inelastic electron-light scattering generates energy-gain and energy-loss sidebands around the zero-loss peak, separated by the photon energy $E_\mathrm{ph}$. The IELS spectrum serves as an energy reference.
\textbf{c}, Energy spectrum projected onto the two-dimensional electron detector. The $90^\circ$ magnetic prism disperses the sidebands according to their energy and focuses each sideband in the dispersive plane. Because of the aberrations of the prism, the traces on the detector are bent and blurred instead of forming regularly spaced straight lines. The green trace marks the zero-loss energy $E_0$.
\textbf{d}, Computational aberration correction and calibration are performed with the energy spectrum reference. After correction and calibration, the detector traces of energy sidebands are recovered as regularly spaced straight lines along the non-energy-dispersive direction.
Colors link corresponding electron energies across panels.}
\label{Fig:1}
\end{figure*}

Over the past decades, free-electron-light interactions have developed into a versatile platform for probing and controlling both electrons and optical fields~\cite{polmanElectronbeamSpectroscopyNanophotonics2019,roques-carmesFreeelectronlightInteractionsNanophotonics2023,garciadeabajoRoadmapQuantumNanophotonics2025}. Free electrons enable nanoscale spectroscopy and probe local excitations down to the atomic scale. Working together with an electron microscope, electron energy-loss spectroscopy (EELS)~\cite{egertonElectronEnergyLossSpectroscopy2011,colliexEarlyPresentFuture2022} performs electron spectroscopy by measuring the energy loss of an electron and retrieving excitation information of the specimen under investigation. EELS allows elemental and chemical mapping at atomic resolution~\cite{egertonElectronEnergyLossSpectroscopy2011,browningAtomicresolutionChemicalAnalysis1993}, vibrational spectroscopy of phonons and molecules in the electron microscope~\cite{krivanekVibrationalSpectroscopyElectron2014}, momentum-resolved measurements of collective excitations~\cite{hageNanoscaleMomentumresolvedVibrational2018}, and the characterization of plasmonic and photonic nanostructures~\cite{nelayahMappingSurfacePlasmons2007,garciadeabajoOpticalExcitationsElectron2010a,polmanElectronbeamSpectroscopyNanophotonics2019}.

The EELS spectrometer features a sector magnet as its core dispersive element to separate electrons with different energies, which is similar to an optical prism and so is called a magnetic prism \cite{egertonElectronEnergyLossSpectroscopy2011}. But a simple magnetic prism suffers from insufficient focusing capability and serious aberrations that hamper its spectroscopic functionality \cite{shumanCorrectionSecondorderAberrations1980}. In the early days of spectrometer design, researchers already combined optimized magnetic prism edge angles and pole-face curvatures with multipole correctors to enable its energy-resolving capability \cite{creweHighResolutionElectron1971a,isaacsonHighPerformanceElectron1983a}. Building on this approach, Krivanek et al.\ placed sextupoles before and after the prism to compensate for its dominant second-order aberrations and added quadrupoles after the prism to magnify the dispersion for parallel detection \cite{brownFirstSecondorderMatrix1967, krivanekParallelDetectionElectron1987}.
Additional multipole optics after the prism then extended the spectrometer from spectroscopy to energy-filtered imaging \cite{krivanekDevelopmentsEELSInstrumentation1991}.
This line of development underlies today's commercial post-column instruments: the Gatan Imaging Filter (GIF) \cite{gubbensGIFQuantumNext2010,menonAutomaticCorrectionSpectral2009} and the CEOS Energy Filtering and Imaging Device (CEFID) \cite{kahlTestCharacterizationNew2019}, and the Nion spectrometer, which is optimized for high-resolution spectroscopy \cite{krivanekHighenergyresolutionMonochromatorAberrationcorrected2009a}.
When combined with an electron monochromator and higher-order multipole correction, the Nion spectrometer has achieved meV-level energy resolution, enabling vibrational spectroscopy in the electron microscope \cite{krivanekSub10MeVEnergy2014, krivanekProgressUltrahighEnergy2019a}.

Optical modulation of free electrons provides a means of controlling electron quantum states and of performing spectroscopy of nanophotonic systems~\cite{feistQuantumCoherentOptical2015,echternkampRamseytypePhaseControl2016,dahanImprintingQuantumStatistics2021,feistCavitymediatedElectronphotonPairs2022,polmanElectronbeamSpectroscopyNanophotonics2019}. An electron traversing the optical near field of a nanostructure can absorb or emit photons, thereby imprinting a coherent energy and phase modulation onto its wavefunction. This interaction is termed inelastic electron-light scattering (IELS)~\cite{barwickPhotoninducedNearfieldElectron2009,garciadeabajoMultiphotonAbsorptionEmission2010,parkPhotoninducedNearfieldElectron2010,feistQuantumCoherentOptical2015,talebiStrongInteractionSlow2020}. IELS has been applied to the characterization of optical near fields and nanophotonic modes~\cite{piazzaSimultaneousObservationQuantization2015,wangCoherentInteractionFree2020a,kfirControllingFreeElectrons2020a,henkeIntegratedPhotonicsEnables2021,garciadeabajoSpectrometerFreeElectronSpectromicroscopy2025}, to the generation of attosecond electron pulse trains and the sub-cycle mapping of optical fields~\cite{priebeAttosecondElectronPulse2017,morimotoDiffractionMicroscopyAttosecond2018,kozakPonderomotiveGenerationDetection2018,ryabovElectronMicroscopyElectromagnetic2016}, and to on-chip laser-driven electron acceleration~\cite{peraltaDemonstrationElectronAcceleration2013,breuerLaserBasedAccelerationNonrelativistic2013,sapraOnchipIntegratedLaserdriven2020,shilohElectronPhasespaceControl2021,chloubaCoherentNanophotonicElectron2023,roques-carmesFreeelectronlightInteractionsNanophotonics2023}.

Photonic chip-based microresonators have emerged as a novel platform for implementing optical modulation of free electrons and have enabled the development of continuous-wave phase modulation of a continuous electron beam \cite{henkeIntegratedPhotonicsEnables2021}, quantum optical state generation \cite{feistCavitymediatedElectronphotonPairs2022, arendElectronsHeraldNonclassical2025}, and probing nonlinear optical phenomena \cite{yangFreeelectronInteractionNonlinear2024}.

During the optical modulation, IELS generates energy-gain and energy-loss electrons through photon absorption and emission, respectively. In the electron spectrum, IELS appears as discrete energy sidebands (``photon sidebands'') at $E_0 \pm N\hbar\omega_0$ ($N = 1, 2, \ldots$), where $E_0$ is the incident electron energy and $\omega_0$ is the optical angular frequency.

\begin{figure*}[ht]
\centering
\includegraphics[width=\textwidth]{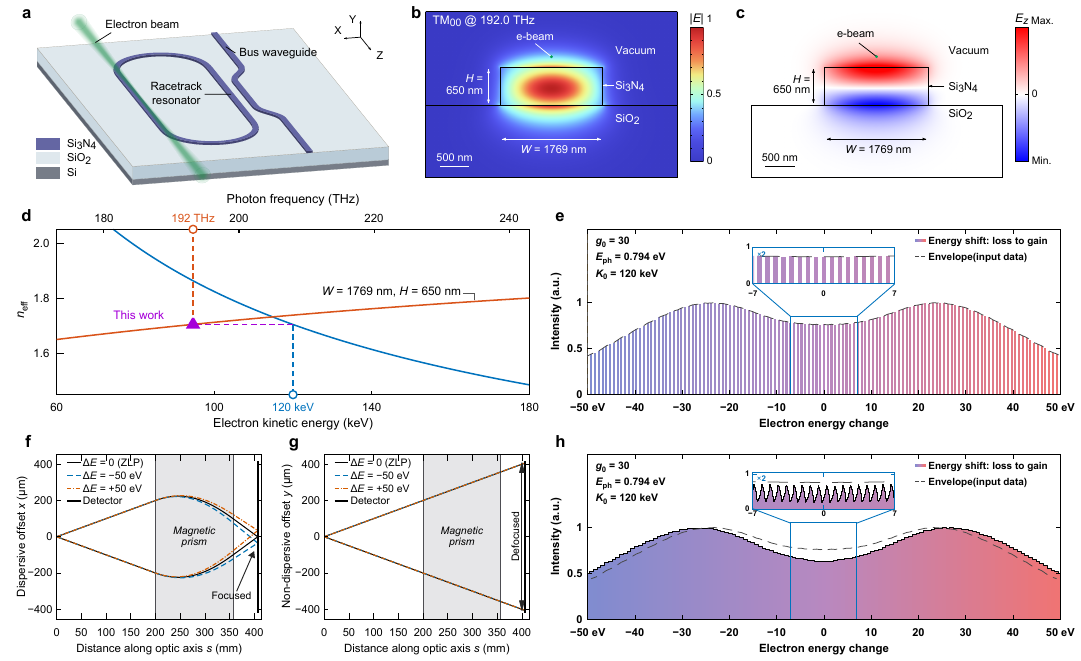}
\caption{\textbf{Electron-light interaction with a \ce{Si3N4} photonic chip-based microresonator.}
\textbf{a}, Schematic of the racetrack microresonator and the electron beam passing above it.
\textbf{b,c}, Simulated electric-field magnitude (\textbf{b}) and field component along the electron-beam direction (\textbf{c}) of the optical mode in the waveguide. The green dot marks the electron beam.
\textbf{d}, Phase matching between the optical mode (orange) and the electron (blue). The triangle marks the operating point.
\textbf{e}, Input electron spectrum: sidebands with a known, uniform energy spacing. The dashed curve marks the spectral envelope.
\textbf{f,g}, Simulated electron trajectories through the magnetic prism (gray) in the dispersive (\textbf{f}) and non-dispersive (\textbf{g}) planes. Trajectories of electrons with $-50$, 0, and $+50$~eV energy changes are displayed. The rays are focused on the detector in \textbf{f} and spread out in \textbf{g}.
\textbf{h}, Output spectrum recorded on the detector and integrated along $y$, the non-dispersive direction. The dashed curve is the envelope of the input spectrum in \textbf{e}. The aberrations of the magnetic prism cause significant distortions of the output spectrum relative to the input.}
\label{Fig:2}
\end{figure*}

Owing to the precisely defined sideband spacing, set by the optical frequency of a narrow-linewidth continuous-wave laser, and the large number of sidebands ($>100$) generated at milliwatt-level optical power through cavity-enhanced, phase-matched electron-light scattering, the IELS electron spectrum serves as a highly accurate energy reference spanning a wide energy range, like an energy ``ruler''.

By precisely measuring the optical frequency and hence the photon energy, the IELS energy ruler has been reported to calibrate an EELS spectrometer and correct its nonlinearity and irregularity, leading to 20-fold improved measurement accuracy \cite{yangUnifyingFrequencyMetrology2025}. However, this calibration simply considers the EELS system as a black-box system producing one-dimensional spectral data, overlooks the non-dispersive direction, and does not unleash the full potential of computational aberration correction and calibration by combining an energy ruler with a parallel detection system commonly employed in a modern electron spectrometer.


Here, we introduce an optically referenced framework for computational aberration correction and calibration in electron spectroscopy. A photonic-chip microresonator generates a dense comb of electron energy sidebands whose spacing is fixed by the optical frequency. When recorded on a two-dimensional detector, these sidebands provide multiple energy references and thereby reveal the energy mapping and spectrometer distortions across both the dispersive and non-dispersive directions. The resulting frequency-referenced energy map corrects deterministic distortions that are encoded in the detector coordinates, while residual spectral broadening is recovered computationally on the calibrated energy axis. Together, these operations constitute the computational aberration-correction framework developed here. To demonstrate the principle under deliberately demanding conditions, we consider a $90^\circ$ homogeneous-field magnetic sector without hardware aberration correctors. Under practical conditions including detector misalignment, noise and higher-order aberrations, the simulations show nonlinear energy deviations reaching several electronvolts across the detector. Computational correction suppresses the modeled aberration contributions that are encoded in the two-dimensional spectrum to the few-millielectronvolt level, restores the calibrated energy axis, resolves otherwise merged spectral features and narrows the reconstructed zero-loss peak from 1.04~eV to 0.15~eV. To further assess the practical utility of the proposed correction framework, we evaluate two representative EELS cases spanning both core-loss and low-loss regimes: energy calibration of the Ni~$L_3$--$L_2$ core-loss edges in NiO and correction of low-loss spectra acquired with the electron probe positioned approximately $5\ \mathrm{nm}$ from a $410\ \mathrm{nm}$ $\mathrm{SiO}_2$ microsphere. These evaluations demonstrate that our approach accurately resolves distinct spectral features across widely separated energy-loss regimes, underscoring its versatility and practical utility for quantitative EELS correction.

\begin{figure*}[!t]
\centering
\includegraphics[width=\textwidth]{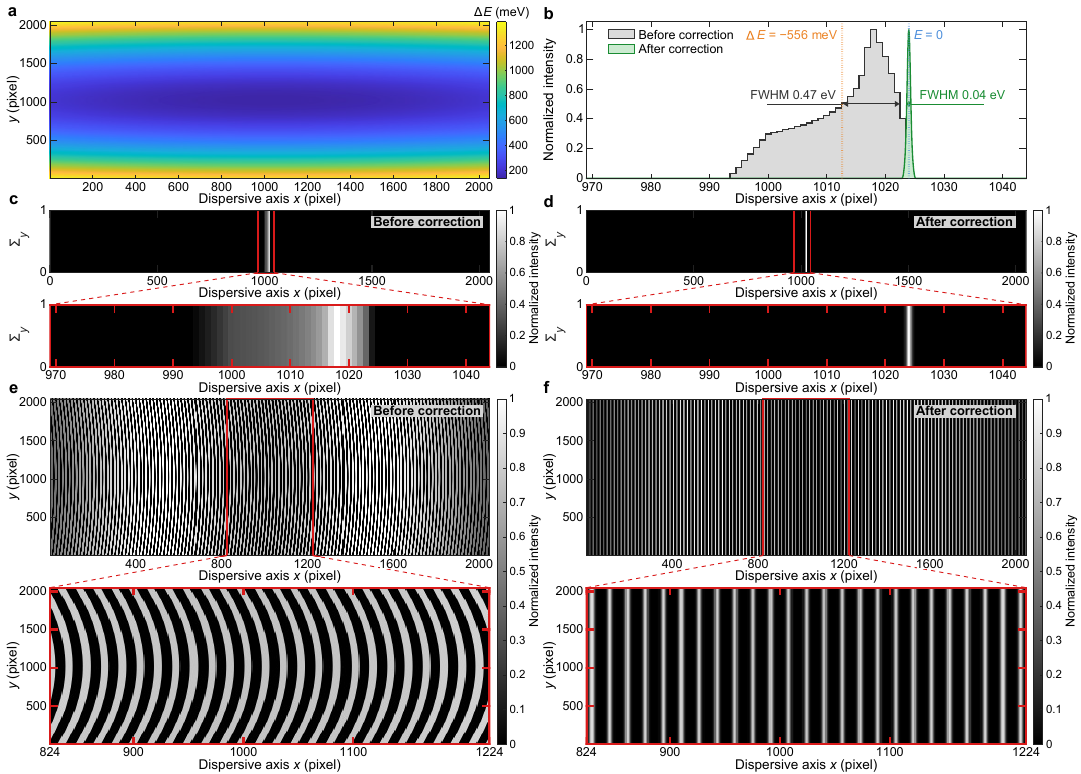}
\caption{\textbf{Computational aberration correction of an electron spectrometer.}
\textbf{a}, Aberration-induced nonlinear deviation $\Delta E$ in the energy mapping across the detector.
\textbf{b}, Zero-loss peak (ZLP) integrated along the non-dispersive axis $y$ before (gray) and after (green) correction.
\textbf{c,d}, ZLP on the detector before (\textbf{c}) and after (\textbf{d}) correction. Before correction, the ZLP is broadened along the dispersive direction, and its integrated profile in \textbf{b} is asymmetric, with its centroid shifted by $-556$~meV from $E=0$. After correction, it forms a narrow line at $E=0$, and the FWHM of the integrated profile decreases from 0.47~eV to 0.04~eV.
\textbf{e,f}, IELS sidebands on the detector before (\textbf{e}) and after (\textbf{f}) correction. Before correction, the isochromatic lines are curved and unevenly spaced; after correction, they are straight, uniformly spaced and narrower.
In \textbf{c}--\textbf{f}, the lower panels show magnified views of the regions marked by the red boxes.}
\label{Fig:3}
\end{figure*}

\section{Photonic chip-based aberration correction of an electron spectrometer}
\label{sec:principle}


We propose a two-dimensional (2D) energy calibration of a minimal EELS spectrometer that uses IELS with an integrated photonic microresonator as an optical energy reference \cite{henkeIntegratedPhotonicsEnables2021}.
Figure~\ref{Fig:1} illustrates the principle of optically referenced computational energy calibration and aberration correction.
A fiber-coupled racetrack microresonator is placed in the column of a transmission electron microscope (TEM) and pumped by a narrow-linewidth, continuous-wave (CW) laser at a wavelength of about 1561~nm. A 120-keV electron beam (e-beam) passes over the straight section of the racetrack microresonator in an aloof geometry---the e-beam travels parallel to the straight waveguide without intersecting any material (Fig.~\ref{Fig:1}a).

The optical near field around the waveguide induces IELS, a stimulated process in which an electron absorbs or emits multiple photons~\cite{barwickPhotoninducedNearfieldElectron2009,feistQuantumCoherentOptical2015}. The IELS redistributes the electron spectrum into ``photon sidebands'' at energies $E_N=NE_\mathrm{ph}$ relative to the zero-loss energy, where $N$ the sideband order represents the number of photons absorbed or emitted by the electron (Fig.~\ref{Fig:1}b).

\begin{figure*}[ht]
\centering
\includegraphics[width=\textwidth]{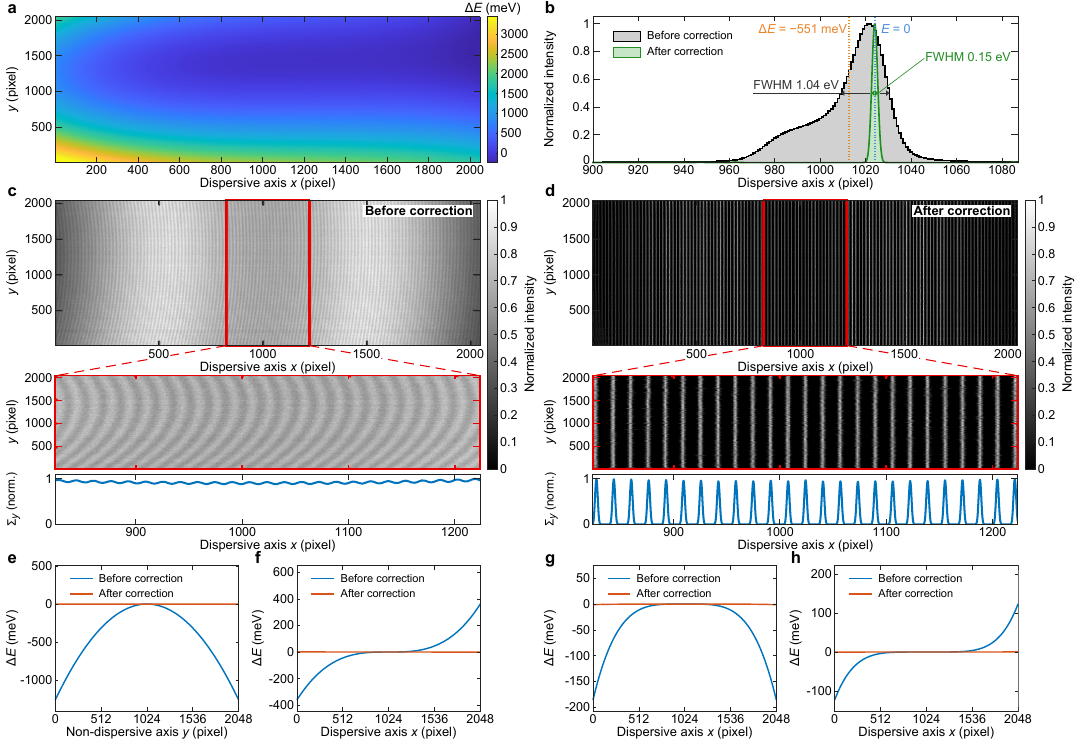}
\caption{\textbf{Computational aberration correction under practical experimental conditions.}
\textbf{a}, Aberration-induced nonlinear deviation $\Delta E$ in the energy mapping across the detector.
\textbf{b}, ZLP summed along the non-dispersive axis $y$ before (gray) and after (green) correction. The full computational correction, comprising two-dimensional energy remapping and deconvolution on the calibrated energy axis, removes the centroid shift $\Delta E=-551$~meV relative to $E=0$ and reduces the FWHM from 1.04~eV to 0.15~eV.
\textbf{c,d}, IELS spectrum on the detector before (\textbf{c}) and after (\textbf{d}) correction. The lower panels show magnified views of the regions marked by the red boxes, together with the profiles summed along $y$, $\Sigma_y$, normalized to their maximum. Before correction, the isochromats are curved and the sidebands appear only as a weak modulation in $\Sigma_y$; after correction, the sideband lines are straight, narrower, and parallel to the non-dispersive axis, and the individual sidebands are fully resolved.
\textbf{e}--\textbf{h}, Contribution to $\Delta E$ of the second-order term $(x|b^2)$ as a function of $y$ (\textbf{e}) and of the third- (\textbf{f}), fourth- (\textbf{g}), and fifth-order (\textbf{h}) dispersion terms $(x|\delta^3)$, $(x|\delta^4)$, and $(x|\delta^5)$ as a function of $x$, before (blue) and after (orange) correction.}
\label{Fig:4}
\end{figure*}

As the optical frequency and hence the photon energy are invariant and robust against instrument settings, instabilities, stray fields, electromagnetic interference, drifts of the accelerating voltage and of the spectrometer excitation, and chemical shifts of the specimen, the multi-sideband, comb-like IELS electron spectrum serves as an ideal ``ruler'' energy reference, with each sideband or comb tooth as a ``ruler tick''\cite{feistQuantumCoherentOptical2015,henkeIntegratedPhotonicsEnables2021,yangUnifyingFrequencyMetrology2025}.

Compared with other implementations, a photonic-chip modulator is well suited as an energy reference for three reasons~\cite{henkeIntegratedPhotonicsEnables2021,feistQuantumCoherentOptical2015}: first, the single-frequency CW laser makes the uncertainty of $E_\mathrm{ph}$ negligible on the energy scale of the spectrometer; second, the high coupling efficiency produces more than a hundred sidebands spanning the full range of the detector; and third, unlike ultrafast TEM~\cite{feistQuantumCoherentOptical2015}, the scheme uses a fiber-coupled sample holder in a conventional TEM and requires neither a pulsed laser nor a photoemission source.

High-performance electron spectroscopy could be achieved by first recording and analyzing the reference electron spectrum \cite{yangUnifyingFrequencyMetrology2025,websterCorrectionEELSDispersion2020a}. To highlight the computational aberration correction and calibration capability of our approach, we consider a magnetic prism spectrometer in its simplest form - a $90^\circ$ sector magnet with a homogeneous magnetic field - without any hardware electron-optical aberration correctors \cite{engeDEFLECTINGMAGNETS1967,egertonElectronEnergyLossSpectroscopy2011}. Historically, this simple spectrometer design has notoriously poor performance and is incapable of generating high-quality electron spectra \cite{creweHighResolutionElectron1971a,parkerDesignMagnetic1978,shumanCorrectionSecondorderAberrations1980,krivanekParallelDetectionElectron1987}.

The spectrometer projects the dispersed IELS electron spectrum onto a parallel-detection, 2D pixelated detector. The magnetic prism focuses a monochromatic electron beam in the dispersive plane, so that each sideband of the spectrum appears as a line on the detector. The aberrations of the spectrometer curve and broaden these lines, and each sideband forms a curved isochromat on the detector (Fig.~\ref{Fig:1}).

Since the IELS sideband energies could be accurately measured by optical frequency metrology, one could use the equidistant sidebands as an energy standard to determine a precise energy map $E_\mathrm{cal}(x,y)$ over the entire detector. Once the energy mapping has been determined, computational aberration correction and calibration are applied to the spectrum of interest after acquisition, enabling high-performance electron spectroscopy. Figures~\ref{Fig:1}c and \ref{Fig:1}d illustrate this for the IELS spectrum: the computational aberration correction transforms the curved, broadened isochromats in the raw detector image (Fig.~\ref{Fig:1}c) into narrow, straight lines parallel to the non-dispersive axis (Fig.~\ref{Fig:1}d), as expected for a high-performance electron spectrometer.

A \ce{Si3N4} racetrack microresonator mediates phase-matched electron--light interaction and generates the IELS electron spectrum (Fig.~\ref{Fig:2}a). The electron beam travels parallel to the straight waveguide section and interacts with the evanescent optical field of the fundamental transverse magnetic (TM) waveguide mode. The simulated mode profiles (Fig.~\ref{Fig:2}b,c) show a strong longitudinal field component along the electron trajectory. The phase-matching condition requires the optical phase velocity to equal the electron velocity, which is met at an optical frequency of 192.0~THz ($E_\mathrm{ph}=0.794$~eV) and an electron energy of 120~keV (Fig.~\ref{Fig:2}d).

Owing to cavity enhancement and phase matching, the photonic-chip-based modulator enables highly efficient electron--light interaction~\cite{henkeIntegratedPhotonicsEnables2021}. In our model, an input optical power of only 9.18~$\mu$W and an effective interaction length of 80~$\mu$m yield a dimensionless coupling parameter $|g|\approx30$, which characterizes the electron--light interaction strength. Such a low optical power is a key advantage of the photonic-chip-based modulator. In the resulting IELS spectrum, the $N$th sideband has an occupation probability of $J_N^2(2|g|)$, and the spectrum spans about $4|g|$ sidebands, that is, an energy range of about $4|g|E_\mathrm{ph}$~\cite{garciadeabajoMultiphotonAbsorptionEmission2010,parkPhotoninducedNearfieldElectron2010,feistQuantumCoherentOptical2015,henkeIntegratedPhotonicsEnables2021}. A sufficiently strong interaction therefore allows the IELS spectrum to cover the entire detector, as required for computational aberration correction and calibration. Because $|g|$ scales with the square root of the input power, this energy range can be enlarged or reduced simply by adjusting the optical power, so that the sideband comb can be matched to the energy window of a given measurement.

For the parameters used here, an optical input power of only approximately 9~$\mu$W produces $|g|\simeq30$ and a sideband reference spanning approximately $\pm$50~eV, chosen to match the simulated detector window. This range is not a fundamental limitation of the method: the number and energy span of the IELS sidebands increase with the interaction strength, and substantially broader, kiloelectronvolt-scale, IELS spectra have been demonstrated at stronger coupling. The optical reference can therefore be adapted to substantially wider EELS energy windows by increasing the interaction strength or otherwise engineering the electron--light coupling.


\begin{table*}[!tp]
\centering
\caption{\textbf{Aberration coefficients and zero-loss peak widths before and after computational aberration correction.}}
\label{Tab:1}
\includegraphics[width=\textwidth]{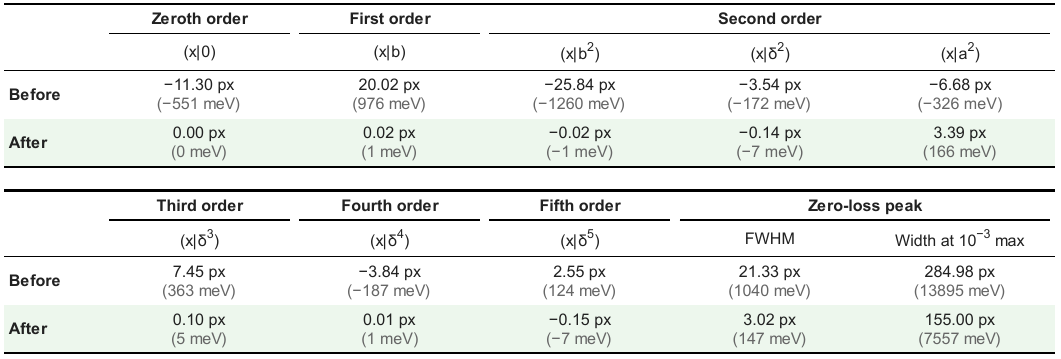}
\end{table*}

\section{Optically referenced computational aberration correction and calibration}

An electron spectrometer disperses electrons according to their kinetic energy. In a magnetic prism, the Lorentz force deflects each electron along a circular trajectory with radius of curvature $\rho = p/(eB)$, where $p$ is the electron momentum, $e$ the elementary charge, and $B$ the magnetic flux density. Electrons of different energies therefore exit the prism at different angles and arrive at different positions in the image plane, where the detector is placed. A simple $90^\circ$ homogeneous-field sector magnet with normal entrance and exit faces provides this energy dispersion (Fig.~\ref{Fig:2}f,g). In the dispersive (radial) plane, it images the source point onto the detector (point-to-point focusing) and disperses electrons of different energies along the dispersive direction $x$; in the non-dispersive (axial) plane, it has no first-order focusing action, so the beam remains unfocused and extends over the height of the detector.

However, aberrations of the electron-optical system distort the spectrometer output. In an ideal spectrometer, the landing position along the dispersive direction depends only on the electron energy. In practice, it also depends on the entrance angles, because electrons entering the prism at different angles follow different trajectories and are not refocused to the same point. For a point source, the landing position can be expanded as a Taylor series in the entrance angles and the relative momentum deviation \cite{brownFirstSecondorderMatrix1967}, as given in Eq.~\eqref{eq:xexp}:

\begin{equation}
\begin{aligned}
  x={}&(x|a)\,a+(x|b)\,b+(x|\delta)\,\delta\\
      &+(x|a^2)\,a^2+(x|ab)\,ab+(x|a\delta)\,a\delta\\
      &+(x|b^2)\,b^2+(x|b\delta)\,b\delta+(x|\delta^2)\,\delta^2+\mathcal{O}(3),
\end{aligned}
\label{eq:xexp}
\end{equation}
where $x$ is the landing position on the detector along the dispersive direction, $a$ and $b$ are the entrance angles in the dispersive and non-dispersive planes, respectively, $\delta$ is the relative momentum deviation from that of the reference electron, and $(x|\cdots)$ are the transfer-map coefficients. The first-order dispersion is $(x|\delta)$. The prism focuses only in the dispersive plane: $(x|a)$ vanishes in the image plane, whereas in the non-dispersive plane the electrons spread along $y$ on the detector as $y\approx(y|b)\,b$. Midplane symmetry eliminates $(x|b)$ and all other terms odd in $b$. In practice, an in-plane rotation of the detector by a small angle $\theta$ mixes this spread into $x$, giving $(x|b)\approx\theta\,(y|b)$, $(x|ab)\approx\theta\,(y|ab)$, and $(x|b\delta)\approx\theta\,(y|b\delta)$.

Because the coefficient $(y|b)$ is large in the absence of focusing in the $y$ direction, even a small detector rotation produces a significant tilt$(x|b)$, thereby tilting the isochromats. Similarly, a detector displaced from the image plane gives rise to a nonzero$(x|a)$. We therefore retain all terms in Eq.~\eqref{eq:xexp}. The second-order terms comprise the geometric aberrations $(x|a^2)$, $(x|ab)$, and $(x|b^2)$; the chromatic aberrations, $(x|a\delta)$ and $(x|b\delta)$ the second-order dispersion$(x|\delta^2)$. Here, $\mathcal{O}(3)$ denotes terms of third and higher orders.

Because the incident beam has a finite angular divergence in both planes, different aberration terms leave different signatures in the two-dimensional detector image and are therefore corrected in different ways. To leading order, the non-dispersive entrance angle $b$ is mapped onto the non-dispersive detector coordinate ($y$). Aberration terms that depend on $b$ and the momentum deviation $\delta$, including $(x|b)$, $(x|b^2)$, $(x|b\delta)$ and higher-order combinations, therefore produce deterministic distortions of the isochromats across the detector. These distortions are directly measured by the sideband references and removed through the two-dimensional energy mapping. By contrast, the dispersive entrance angle $a$ is not independently resolved on the detector. Terms involving $a$, such as $(x|a)$, $(x|a^2)$, $(x|ab)$ and $(x|a\delta)$, therefore produce an unresolved distribution of landing positions and appear primarily as spectral broadening rather than a deterministic coordinate displacement. They cannot in general be removed by energy remapping alone. However, the optically referenced energy map establishes an accurate and common energy coordinate on which this residual broadening can be treated computationally. In the present implementation, we use deconvolution for this purpose. We therefore use the term computational aberration correction to describe the overall framework combining frequency-referenced energy mapping with computational recovery of the residual spectrometer response.

Figure~\ref{Fig:2}e shows the input spectrum, which contains approximately 125 sidebands with a known, uniform energy spacing within the energy window of the detector. We take this ideal IELS spectrum as the input so that the output spectrum is determined solely by the performance and aberrations of the spectrometer. An electron spectrometer converts such a spectrum into a spatial distribution on the detector. Here, the dispersion is performed by a $90^\circ$ homogeneous-field sector magnet, the simplest form of magnetic prism. In the dispersive plane, the prism disperses electrons of different energies along $x$ and focuses them onto the detector (Fig.~\ref{Fig:2}f). In the non-dispersive plane, the beam is not focused and extends over the height of the detector (Fig.~\ref{Fig:2}g).

Because the prism provides only first-order focusing, electrons entering at different angles $a$ and $b$ arrive at different positions along the $x$ direction. To second order, these angle-dependent displacements are described by the aperture aberration coefficients $(x|a^2)$ and $(x|b^2)$.

\begin{figure*}[ht]
\centering
\includegraphics[width=\textwidth]{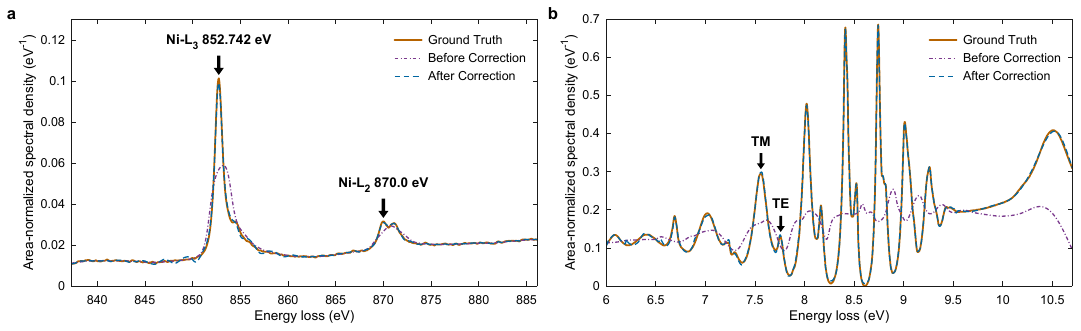}
\caption{\textbf{Computational correction of core-loss and low-loss EELS spectra.} 
\textbf{a,} NiO core-loss EELS spectra before and after energy correction. The uncorrected spectrum is the electron energy-loss spectrum obtained by integration along the non-dispersive direction for an electron beam with $\beta = 0.5~\mathrm{mrad}$. Arrows mark the corrected Ni L$_3$ peak and the Ni L$_2$ reference peak.
\textbf{b,} EELS spectra of SiO$_2$ microspheres before and after energy correction. The uncorrected spectrum was obtained in the same way for an electron beam with $\beta = 1~\mathrm{mrad}$. Arrows mark the transverse magnetic ($\mathrm{TM}$) and transverse electric ($\mathrm{TE}$) mode peaks that are resolved after correction.}

\label{Fig:5}
\end{figure*}

Figure~\ref{Fig:2}h shows the effect of these aberrations on the recorded IELS spectrum, which is obtained by integrating the detector image along the non-dispersive direction. The angle-dependent displacements smear each sideband along the dispersive direction, which broadens the sidebands, reduces their contrast, and degrades the energy resolution. Because $(x|a^2)$ and $(x|b^2)$ depend quadratically on the entrance angles, the displacements are distributed asymmetrically about the paraxial image position, and their mean does not vanish. Consequently, each sideband is distorted into an asymmetric peak, and the entire spectrum is rigidly shifted along the dispersive direction relative to the input spectrum.

We perform computational aberration correction and calibration using the IELS spectrum as an energy reference. On the two-dimensional pixelated detector, each isochromatic line of the IELS spectrum corresponds to a well-defined energy change of $N\hbar\omega$, where $N$ denotes the sideband order. These lines therefore provide calibration points for constructing a two-dimensional energy mapping, $E_\mathrm{cal}(x,y)$ which assigns a calibrated energy to every detector pixel. Here, $x$ and $y$ denote the positions along the dispersive and non-dispersive directions, respectively. Figure~\ref{Fig:3}a shows the aberration-induced deviation $\Delta E(x,y)$, defined as the difference between $E_\mathrm{cal}(x,y)$ and the nominal energy given by the first-order dispersion term $(x|\delta)\,\delta$ in Eq.~\eqref{eq:xexp}. This deviation varies only weakly along $x$ but increases toward the upper and lower edges of the detector $y$, reaching approximately 1.4~eV. A one-dimensional energy axis, even a nonlinear one, can describe only the dependence on $x$ and therefore cannot account for this variation along $y$. The energy mapping must therefore be established across the full two-dimensional detector.

In the workflow considered here, calibration and spectroscopy are performed successively under the same spectrometer settings. An IELS reference spectrum is first acquired and used to determine the two-dimensional energy map and the parameters required for computational correction. The specimen EELS spectrum is subsequently recorded without changing the spectrometer configuration and is transformed using this calibration. The reference acquisition can be repeated when required to track slower changes of the electron-optical system.

The ZLP provides a direct test of the correction. Because ZLP electrons undergo no energy exchange, any displacement that $E=0$ arises solely from the geometric aberrations, which depend on the entrance angles. Before correction, the ZLP is broadened along the dispersive direction (Fig.~\ref{Fig:3}c). After correction, it forms a narrow line at $E=0$ (Fig.~\ref{Fig:3}d). The profiles integrated along $y$ show the same improvement (Fig.~\ref{Fig:3}b). Before correction, the profile is broadened and asymmetric, and its centroid is shifted by $-556$~meV from $E=0$. This centroid shift is the rigid shift introduced by the second-order geometric aberrations. After correction, the profile becomes a single narrow peak centered at $E=0$. The full width at half maximum (FWHM) of the ZLP decreases from 470\,meV to 40\,meV, improving the energy resolution by a factor of approximately 12.

The same correction applies across the entire energy range of the detector. As a second example, the spectrum of interest is the IELS spectrum itself.
For EELS, the chromatic aberrations and the nonlinearity of the dispersion are more critical than the energy-independent terms, because they distort the energy axis itself and cannot be detected by ZLP alignment. The sidebands sample these terms at every sideband energy in every row (Fig.~\ref{Fig:3}e,f). Before correction, the isochromats are curved and unevenly spaced (Fig.~\ref{Fig:3}e). After correction, they become straight, uniformly spaced, and narrower lines parallel to the non-dispersive direction (Fig.~\ref{Fig:3}f).

A single acquisition thus determines the dispersion and its nonlinearity in every row. Because the energy mapping can include terms of any order, the method corrects aberrations of arbitrary order that are encoded in the two-dimensional energy mapping, including higher-order terms in $b$ and $\delta$. On the resulting energy axis, our computational approach simultaneously corrects the broadening of the spectral lines.

\section{Computational aberration correction under practical conditions}
\label{sec:continuous}
Real electron spectrometers contain higher-order aberrations and practical imperfections beyond those captured by a second-order transfer-matrix description. They also exhibit detector misalignment, finite instrumental energy resolution and detection noise. To test the computational correction under these conditions, we augment the second-order magnetic-sector model with representative third- to fifth-order spectrometer distortions, an in-plane detector rotation, Poisson and read noise, and finite spectral broadening. The higher-order distortions are introduced phenomenologically because they are not generated by the second-order matrix formalism; they represent realistic forms and magnitudes of higher-order electron-optical and alignment imperfections rather than the field-specific coefficients of a particular magnet geometry. This model therefore provides a practical robustness test of whether the optically referenced correction remains effective when the measured spectrum contains multiple simultaneous aberrations and experimental imperfections.

Figure~\ref{Fig:4}a shows $\Delta E(x,y)$ under practical conditions. Computed from the IELS sidebands, this deviation represents the nonlinear part of the energy mapping. Compared with the ideal case (Fig.~\ref{Fig:3}a), $\Delta E(x,y)$ becomes asymmetric about the detector center, reflecting contributions odd in $x$ and $y$ from the detector rotation and the higher-order aberrations. The deviation reaches about 3.2~eV at the lower-left corner of the detector.

The ZLP marks a single, zero-loss energy and therefore isolates the geometric aberrations, which set the energy resolution. Before correction, the dominant second-order term $(x|bb)$ produces an energy deviation exceeding 1~eV toward the edges of the detector along the non-dispersive direction (Fig.~\ref{Fig:4}e), and the integrated ZLP is broadened and shifted from $E=0$ (Fig.~\ref{Fig:4}b). After correction, the ZLP is centered at $E=0$ and substantially narrowed.

The IELS sidebands, in turn, span the full energy range of the detector and therefore probe the energy-dependent aberrations. Before correction, the isochromatic lines are curved, and the sidebands merge in the integrated profile (Fig.~\ref{Fig:4}c). After correction, the lines are straight and parallel to the non-dispersive axis, and the individual sidebands are fully resolved (Fig.~\ref{Fig:4}d). The third- to fifth-order terms produce energy deviations of up to several hundred millielectronvolts toward the edges of the detector along the dispersive direction (Fig.~\ref{Fig:4}f--h), which the computational aberration correction removes across the entire detector.

Table~\ref{Tab:1} summarizes the aberrations and ZLP widths before and after computational aberration correction. The fit includes all terms of Eq.~\eqref{eq:xexp} that depend only on $b$ and $\delta$, including the cross term $(x|b\delta)$ and the higher-order dispersion terms $(x|\delta^n)$, where $(x|\delta^n)$ denotes the coefficient of $\delta^n$ in the expansion of $x$. After correction, the displacements produced by these terms are reduced by up to three orders of magnitude: the ZLP displacement $(x|0)$ from $-11.30$~px ($-551$~meV) to 0.00~px (0~meV); the first-order term $(x|b)$, which vanishes for the ideal prism by midplane symmetry and here arises from the in-plane detector rotation, from 20.02~px (976~meV) to 0.02~px (1~meV); the second-order term $(x|b^2)$ from $-25.84$~px ($-1260$~meV) to $-0.02$~px ($-1$~meV); and the energy-dependent terms $(x|\delta^n)$, $n=2$--5, from up to 7.45~px (363~meV) to within 0.15~px (7~meV). Before correction, $(x|b)$ broadens every line after summation along $y$ and, together with $(x|b^2)$, makes the summed line shape asymmetric, but it does not shift the line centroid. After correction, all detector rows share the same linear energy axis and can be summed at full resolution. Deconvolution, as part of the same correction, reduces the magnitude of the broadening caused by $(x|a^2)$ from 6.68~px (326~meV) to 3.39~px (166~meV). The energy resolution improves accordingly: the FWHM of the ZLP narrows from 21.33~px (1040~meV) to 3.02~px (147~meV), a factor of approximately 7, and its width at $10^{-3}$ of the maximum from 284.98~px (13895~meV) to 155.00~px (7557~meV). Computational aberration correction referenced to the IELS sidebands thus enables high-performance electron spectroscopy under practical conditions.

\section{Applications to core-loss and low-loss EELS}
\label{sec:applications}

Using the $90^\circ$ bending-magnet spectrometer model and optical microcavity structure developed in this work, we evaluate the ability of the proposed IELS-based correction to recover specimen EELS spectra distorted by spectrometer aberrations in representative core-loss and low-loss regimes (Fig.~\ref{Fig:5}). The ground-truth spectra are defined as the specimen input spectra prior to propagation through the simulated spectrometer. Specifically, we use an experimentally measured NiO core-loss spectrum and a previously published calculated low-loss spectrum of a silica sphere~\cite{hyunMeasuringFarultravioletWhispering2008}. We enhance electron–light coupling using an optical microcavity to generate high-order IELS sidebands and shift the detector energy window to the vicinity of the Ni $L$ edges for localized energy calibration. The uncorrected and reconstructed spectra are compared directly with the ground-truth input spectra to evaluate the effectiveness of the correction in mitigating spectrometer-induced energy distortions and spectral broadening.

Unlike the approximately $100\,\mathrm{eV}$ detector energy window used in the preceding simulations, the energy-recording configurations considered here are adapted to the respective core-loss and low-loss regimes. The core-loss configuration (NiO, around the Ni $L$ edges) covers a detector energy-loss interval of $837.29\text{--}886.13\,\mathrm{eV}$, whereas the low-loss configuration ($\mathrm{SiO_2}$) spans a detector window of $5.52\text{--}10.98\,\mathrm{eV}$ (displayed over $6.0\text{--}10.7\,\mathrm{eV}$). No additional finite-width ZLP, source-energy broadening, or measurement noise is introduced, allowing the simulations to isolate and assess the correction of spectral distortions introduced by the modeled spectrometer.

For each spectrometer configuration, a separate inelastic IELS reference spectrum was simulated at an optical wavelength of $1550\,\mathrm{nm}$, yielding discrete sideband markers spaced by $\hbar\omega \approx 0.80\,\mathrm{eV}$ to construct the global energy map. We chose coupling strengths of $\vert{}g\vert{}=563$ for the core-loss regime and $\vert{}g\vert{}\simeq7$ for the low-loss regime so that the sideband combs span the full calibration windows. Based on the microresonator design in Methods, these coupling strengths correspond to estimated input powers of $3.31\,\mathrm{mW}$ and $0.51\,\mu\mathrm{W}$, respectively—well below the several hundred milliwatts reported in prior nonlinear microresonator free-electron experiments~\cite{yangFreeelectronInteractionNonlinear2024}. The optical excitation was employed exclusively to generate the IELS correction references and was independent of the specimen spectra.

In both regimes, spectral recovery proceeds in two steps—an IELS-based two-dimensional energy correction followed by Richardson--Lucy deconvolution—applied to distinct ground-truth inputs: in the core-loss (Fig.~\ref{Fig:5}a) and low-loss (Fig.~\ref{Fig:5}b) regimes, these inputs are an experimental NiO spectrum digitized from a monochromated EELS measurement at NIMS~\cite{kimotoMonochromatedEELSNiO2024} and a calculated EELS spectrum for an electron trajectory approximately $5\,\mathrm{nm}$ from a $410\,\mathrm{nm}$-diameter silica sphere~\cite{hyunMeasuringFarultravioletWhispering2008}, respectively. At entrance angular half-widths of $\beta=0.5\,\mathrm{mrad}$ (core-loss) and $\beta=1\,\mathrm{mrad}$ (low-loss), spectrometer aberrations and the energy-dependent response shift the apparent peak positions and broaden the detector signal relative to the ground-truth inputs, degrading the Ni $L_3$ and $L_2$ features in the core-loss regime as well as both narrow whispering-gallery resonances and broader higher-energy-loss features in the low-loss regime. After two-dimensional energy correction and deconvolution, the reconstructed Ni $L_3$ and $L_2$ peaks, TM and TE resonances, and broader spectral features closely match the ground-truth inputs in both peak energy and spectral profile, eliminating the offsets and broadening seen in the uncorrected spectra. These results show that our correction method recovers accurate energy scales and fine spectral structure without tabulated transition energies or manual energy shifts. It is broadly applicable and reproduces standard EELS calibration benchmarks (e.g., the Ni \(L_3\) white line at \(852.75\,\mathrm{eV}\) relative to the zero-loss peak and the separation between the O \(K\) and Ni \(L\) edges)~\cite{egertonElectronEnergyLossSpectroscopy2011,kimotoMonochromatedEELSNiO2024}.

\section{Discussion and outlook}

We introduce an optical modulation-based approach that obtains many electron energy references in every detector row from a single acquisition, with references tied to an optical frequency \cite{yangUnifyingFrequencyMetrology2025}. These references are used to measure the spectrometer aberrations, calibrate the energy axis, and correct the aberrations computationally. Existing EELS calibrations rely on the ZLP or on drift-tube scans and mostly operate on spectra integrated along the non-dispersive direction \cite{egertonElectronEnergyLossSpectroscopy2011,websterCorrectionEELSDispersion2020a,cravenSplicingDualrangeEELS2025}, so that aberration-induced shifts and dispersion variations between detector rows are generally neither measured nor corrected. Row-by-row ZLP alignment corrects only an energy-independent offset, drift-tube calibration requires a sequential sweep, and dedicated aberration measurements, for example from beam-tilt series \cite{guoAutomaticQuantitativeMeasurement2023b}, do not calibrate the energy axis.

This strategy extends to spectroscopy a principle that has transformed electron imaging. In electron holography \cite{gaborNewMicroscopicPrinciple1948,Gabor1971} and ptychography \cite{jiangElectronPtychography2D2018}, aberrations need not be completely eliminated by electron optics hardware before detection; instead, information about the aberrated electron wave is retained in the measurement and the aberrations are subsequently removed computationally. Here, the photonic sideband comb provides the missing spectroscopic analogue: a dense, frequency-referenced energy ruler that encodes the spectrometer response directly on the two-dimensional detector. Distortions that depend on the resolved detector coordinates can therefore be measured and removed through energy remapping, while residual spectral broadening is treated computationally on the resulting calibrated energy axis.

In the present implementation, the reference and specimen spectra are acquired successively. Future implementations could integrate the photonic modulator with the specimen holder or position it elsewhere along the electron-optical column, allowing reference sidebands to be generated intermittently or concurrently with specimen measurements. Such architectures could continuously track changes of the energy mapping and enable real-time computational correction. Because the reference is set by an optical frequency rather than by core-loss edges, it is free of sample-dependent chemical shifts and provides a common energy scale across instruments, facilitating quantitative studies of chemical bonding and near-edge fine structure.

In the Ni~$L_3$--$L_2$ and $\mathrm{SiO}_2$ benchmarks, calibration accuracy has already been maintained by this optical-frequency referencing across dispersion settings and over nearly three orders of magnitude in energy loss. Accordingly, the same calibration scheme extends across the full EELS spectrum. In the low-loss regime, it supports zero-loss-peak and bulk-plasmon dispersion checks~\cite{egertonElectronEnergyLossSpectroscopy2011} as well as measurements of band-gap onsets, vibrational modes, and localised surface plasmons in nanostructures and dielectrics~\cite{krivanekVibrationalSpectroscopyElectron2014,garciadeabajoOpticalExcitationsElectron2010a,nicolettiThreedimensionalImagingLocalized2013}. In the core-loss regime, it enables precise measurement of energy-loss near-edge structure, oxidation-state shifts, spin--orbit splittings, and high-energy ionisation edges~\cite{egertonElectronEnergyLossSpectroscopy2011,brydsonElectronEnergyLoss2001}. Microwatt-to-milliwatt operation minimizes specimen perturbation and heating, enabling low-power, high-precision optical referencing for quantitative EELS.

More broadly, our results suggest a different design philosophy for electron spectroscopy. Conventional spectrometers rely on increasingly elaborate magnetic geometries and multipole optics \cite{shumanCorrectionSecondorderAberrations1980,parkerDesignMagnetic1978} to make the detected spectrum as close as possible to an ideal one before it is recorded. In the approach introduced here, controlled electron-–light interaction instead writes an accurate frequency reference onto the electron beam, allowing spectrometer distortions to be measured directly and corrected computationally after detection. Because the energy references are recorded on the same detector as the spectrum, the correction does not depend on the physical origin of the distortion. It therefore also compensates for practical imperfections that are difficult to address with hardware correctors. Our approach shifts calibration and aberration correction from dedicated electron-optical hardware to an optically referenced computational framework, enabling high-performance spectroscopy with substantially simpler electron optics while also providing a route to correcting residual aberrations and detector nonlinearities in existing instruments. Ultimately, the combination of photonic frequency references and computation could enable electron spectrometers that continuously measure, calibrate and correct their own spectral response.

\bigskip

\noindent\textbf{Methods}

\smallskip

\begin{footnotesize}

\noindent\textbf{Microresonator design and electron-light interaction}:

The IELS input spectrum is generated by the phase-matched interaction between the electrons and the guided mode of a \ce{Si3N4} racetrack microresonator. The resonator sits on a \ce{SiO2} lower cladding and a Si substrate, and its top surface is unclad and exposed to vacuum~\cite{henkeIntegratedPhotonicsEnables2021}. Its straight section, approximately 80~$\mu$m long, is aligned with the electron trajectory (Fig.~\ref{Fig:2}a). The waveguide is $W=1.769~\mu$m wide and $H=650$~nm high. The bus waveguide has the same cross-section, so that the propagation constants of the bus and resonator modes match and the coupling ideality improves.

The dispersion of the guided modes was computed by 2D mode analysis in COMSOL Multiphysics 6.3 (Wave Optics Module), with wavelength-dependent refractive indices of \ce{Si3N4} and \ce{SiO2}, vacuum above the waveguide and scattering boundary conditions. Among these guided modes, we used the fundamental TM$_{00}$ mode, since TM modes provide a preferred longitudinal field component $E_z$ for interaction with the electron beam~\cite{henkeIntegratedPhotonicsEnables2021} (Fig.~\ref{Fig:2}b,c).

$W$ and $H$ were chosen to satisfy the phase-matching condition $v_\mathrm{e}=v_\mathrm{ph}$, where $v_\mathrm{e}$ is the electron velocity and $v_\mathrm{ph}$ is the phase velocity of the optical mode. For an electron kinetic energy $K_0=120$~keV ($v_\mathrm{e}/c=0.5867$), this corresponds to an effective index $n_\mathrm{eff}=1.705$ at the wavelength $\lambda=1561$~nm (192.0~THz, photon energy $E_\mathrm{ph}=0.794048$~eV).

We used an input power of $P_\mathrm{in}\approx9.18~\mu$W in the bus waveguide. For a loaded quality factor $Q_\mathrm{L}=10^{6}$ and a free spectral range $\mathrm{FSR}=210.265$~GHz, the cavity finesse is $\mathcal{F}=Q_\mathrm{L}\,\mathrm{FSR}/f_0\approx1095.13$. Under resonant excitation and critical coupling, $P_\mathrm{cav}/P_\mathrm{in}\simeq\mathcal{F}/\pi\approx348.59$, yielding an intracavity power of $P_\mathrm{cav}\approx3.199$~mW.

Electrons passing above the top surface interact with the evanescent field of this mode. The phase-matched evanescent field decays with a characteristic length $\ell=(v_\mathrm{e}/c)\gamma\lambda/(2\pi)\approx180$~nm, where $v_\mathrm{e}$ is the electron velocity, $\lambda$ the optical wavelength, and $\gamma$ the Lorentz factor (Supplementary Note~2). This length sets the impact parameter required for strong coupling, that is, the distance from the electron-beam center to the top surface of the waveguide.

The electron--light coupling is described by the dimensionless parameter
\begin{equation}
  g=\frac{e}{2\hbar\omega}\int E_z(z)\,e^{-i\omega z/v_\mathrm{e}}\,\mathrm{d}z,
  \label{eq:g_def_main}
\end{equation}
where $e$ is the elementary charge, $z$ is the coordinate along the electron trajectory, $E_z(z)$ is the complex amplitude of the longitudinal electric field along $z$, $v_\mathrm{e}$ is the electron velocity, and $\omega=2\pi f_0$ is the angular frequency of the optical mode at frequency $f_0$ ($\hbar\omega=E_\mathrm{ph}$)~\cite{parkPhotoninducedNearfieldElectron2010,feistQuantumCoherentOptical2015}.

For a phase-matched field of constant amplitude over an effective interaction length $L_\mathrm{eff}\approx 80~\mu\mathrm{m}$, given by the straight section of the racetrack, Eq.~\eqref{eq:g_def_main} reduces, using peak field amplitudes, to
\begin{equation}
  |g|\simeq\frac{e|E_z|L_\mathrm{eff}}{2\hbar\omega},
  \label{eq:g_est}
\end{equation}
so that $|g|$ scales linearly with $L_\mathrm{eff}$, while $|E_z|$ scales with the square root of the intracavity power $P_\mathrm{cav}$. The intracavity power of $P_\mathrm{cav}\approx3.199$~mW corresponds to a longitudinal field amplitude $|E_z|\approx5.955\times10^{5}$~V\,m$^{-1}$ and a coupling strength $|g|\approx30$.

In the direction normal to the top surface, the coupling decays with the distance $d$ of an electron trajectory from the top surface as
\begin{equation}
  g(d)=g_0\,e^{-(d-d_0)/\ell},
  \label{eq:gy}
\end{equation}
where $\ell$ is the decay length of the evanescent field, $d_0=50$~nm is the impact parameter of the beam center, and $g_0=30$ is the coupling at $d=d_0$, consistent with Eq.~\eqref{eq:g_est}. The sideband populations of a single trajectory follow $J_N^2(2|g(d)|)$, where $J_N$ is the Bessel function of the first kind of order $N$, as obtained in the nonrecoil approximation~\cite{parkPhotoninducedNearfieldElectron2010,garciadeabajoMultiphotonAbsorptionEmission2010,feistQuantumCoherentOptical2015}; electron recoil beyond this approximation~\cite{talebiStrongInteractionSlow2020} is negligible at our electron energy. These populations were averaged over the beam profile, which is Gaussian in $d$, centered at $d=d_0$ with a standard deviation of $\sigma_d=80$~nm, and truncated at $d=0$, where the electrons are intercepted by the chip. The beam-averaged IELS spectrum was normalized such that its sideband intensities satisfy $\sum_N I_N=1$.

The ideal IELS spectrum consists of delta-like sidebands with intensities $I_N$. The practical IELS spectrum under experimental conditions is obtained by convolving the ideal spectrum with the ZLP, modeled as a unit-area Voigt profile with a total FWHM of 0.7~eV. This width is comparable to $E_\mathrm{ph}$ and is typical of TEMs equipped with a thermal field-emission gun, such as a Schottky field-emission gun.

\noindent\textbf{Electron optics design}:
In conventional spectrometer design, the entrance and exit edge angles of the prism are chosen so that the prism focuses on both the dispersive and the non-dispersive planes at the same image point. A point source is then imaged stigmatically, which preserves both the energy resolution and the collection efficiency. Focusing on the non-dispersive plane is, however, not required for spectroscopy, because EELS records a spectrum rather than an image \cite{egertonElectronEnergyLossSpectroscopy2011}. Here, the prism is therefore used in its simplest form, a $90^\circ$ homogeneous-field sector with normal boundaries, which focuses only in the dispersive plane and in which the aberrations in the non-dispersive plane are largest. The resulting divergence in the non-dispersive plane and the associated aberrations are handled by computational aberration correction, which removes these aberrations numerically rather than optically, using the IELS spectrum recorded on the two-dimensional detector. Without focusing in the non-dispersive plane, electrons of the same energy are spread along the non-dispersive direction $y$ of the detector, and the aberrations displace them along the dispersive direction $x$ by different amounts in different detector rows, so that each energy is mapped onto a curved isochromat instead of a straight column along $y$. Because the IELS sidebands are spaced by the known photon energy $E_\mathrm{ph}$, they provide energy references in every detector row. From these references, we determine the energy mapping, which assigns an energy to each detector pixel and thereby removes this row-dependent displacement. The aberration terms that contain $a$ further broaden all spectral features within a detector row by the same amount, and this common broadening is likewise removed by computational aberration correction. As a result, all detector rows share a common energy axis, and summation along $y$ yields a one-dimensional spectrum. Since the correction relies only on the known sideband energies recorded in every detector row, it is independent of the focusing properties of the prism and therefore applies equally to double-focusing~\cite{creweHighResolutionElectron1971a,isaacsonHighPerformanceElectron1983a} and aberration-corrected spectrometers.

To quantify these aberrations and evaluate the correction, the spectrometer was modeled up to second order using transfer matrix theory in the coordinates $(x,a,y,b,l,\delta)$, including the fringe fields at the entrance and exit edges~\cite{brownFirstSecondorderMatrix1967,yavorOpticsChargedParticle2009}. Aberrations of third and higher order were not modeled explicitly but were emulated as distortions of known amplitude, as described below.

The prism has a bending radius of 0.1~m, and the electron kinetic energy is $K_0=120$~keV. The detector ($2048\times2048$ pixels) is placed in the image plane and covers $\pm50$~eV at a nominal dispersion of 48.83~meV\,px$^{-1}$. Its central column $x_\mathrm{c}$ corresponds to $E=0$, $y_\mathrm{c}$ is its central row, and $r_\mathrm{e}=1024$~px is its half-width. The detector dispersion is treated as an effective design parameter that can be adjusted through conventional post-sector electron optics; detailed modeling of these magnifying elements lies outside the scope of the present work. Each energy channel was traced from a point source within half-angle $\beta=1$~mrad, $|a|,|b|\le\beta$, and the resulting electron positions were binned into the detector pixels. This acceptance angle was chosen for its scientific relevance, as many EELS studies use collection half-angles of 1~mrad or smaller. At $\beta=1$~mrad, the second-order aberrations that depend on the angles $a$ and $b$ broaden each sideband by 6.67~px within a detector row. After summation along $y$, the curvature of the isochromats caused by the aberrations further broadens each sideband to 30.8~px. This exceeds the sideband spacing of about 16.3~px, so the uncorrected summed spectrum does not resolve the sidebands, and both its envelope and its peak shape differ from those of the ideal IELS spectrum (Fig.~\ref{Fig:2}h).

To emulate practical conditions, we applied three imperfections in sequence. First, the detector was rotated about its normal through the landing point of the elastic axis ray by $\theta=0.0949^\circ$, so that the top and bottom detector rows are displaced by $\pm20$~px along the dispersive direction. The rotation tilts the isochromats relative to the detector columns so that the landing position along $x$ depends on the row; this appears as the first-order term$(x|b)$, which vanishes for the ideal prism by midplane symmetry. Second, higher-order aberrations of the electron-optical system were emulated by a radial image distortion of third and fifth order, as produced by axially symmetric electron lenses, followed by a tilt of the detector about the non-dispersive axis. The center of the distortion is displaced by 307~px from the detector center along the dispersive direction, and at a radial distance equal to the detector half-width the third- and fifth-order distortions displace the image by 5.1 and 2.6~px, respectively. The tilt changes the magnification linearly along $x$ and displaces both detector edges by 2.0~px in the same direction. Along the dispersive direction, these imperfections modify the second-order term $(x|\delta^2)$ and add higher-order energy-dependent terms to Eq.~\eqref{eq:xexp},
\begin{equation}
  x=\cdots+(x|\delta^2)\,\delta^2+\sum_{n=3}^{5}(x|\delta^n)\,\delta^n,
  \label{eq:inject}
\end{equation}
where the dots denote the remaining terms of Eq.~\eqref{eq:xexp}, and $(x|\delta^n)$ denotes $(x|\delta\cdots\delta)$ with $n$ factors of $\delta$. These terms describe a nonlinear dispersion: equal energy intervals are mapped onto unequal intervals on the detector. 

The odd-order terms, associated primarily with radial distortion, produce a symmetric expansion or compression of the energy scale about its central position. In contrast, the even-order terms, associated with off-center distortion and detector tilt, introduce an asymmetric variation in the energy dispersion between the low- and high-energy sides of the spectrum.

The radial distortion also produces mixed terms in $b$ and $\delta$, such as $(x|b^2\delta)$, which are included in the fit and corrected in the same way. Including the intrinsic aberrations of the prism, the largest displacements produced by the energy-dependent terms on the detector are $-3.54$~px ($-172$~meV) for $(x|\delta^2)$, and 7.45~px (363~meV), $-3.84$~px ($-187$~meV), and 2.55~px (124~meV) for $(x|\delta^n)$ with $n=3$, 4, and 5, respectively (Table~\ref{Tab:1}). Third, Poisson noise corresponding to $10^6$ electrons per detector row and Gaussian read noise of 5 electrons rms per pixel were added.

\noindent\textbf{Computational aberration correction}:

For a point source, the landing position along the dispersive direction depends on the energy deviation and on both entrance angles, whereas the position along the non-dispersive direction is determined, to first order, by $b$ \cite{brownFirstSecondorderMatrix1967,yavorOpticsChargedParticle2009}. The angle $a$ is not resolved, because each pixel integrates over it. Each detector row therefore records a complete IELS spectrum, whose sidebands at known energies sample the dispersion at many energies.

By contrast, row-by-row ZLP alignment provides only one energy reference per detector row \cite{egertonElectronEnergyLossSpectroscopy2011,websterCorrectionEELSDispersion2020a}, and multipole-based correction of two-dimensional spectrum distortions requires additional hardware tuning \cite{menonAutomaticCorrectionSpectral2009}. Because the energy mapping is obtained directly from the sideband positions on the detector, it corrects any displacement of the electrons that depends only on their energy and on $b$, regardless of its physical origin. This includes distortions caused by practical imperfections that are difficult to address with hardware correctors, such as an in-plane rotation or lateral offset of the detector, static stray fields between the specimen and the detector, and a shift of the beam energy due to a change of the high voltage. Other imperfections broaden the spectral lines instead of displacing them. These include an axial displacement of the detector from the energy-focusing plane, which makes the landing position depend on the unresolved angle $a$, and fluctuations faster than the acquisition time, such as alternating stray fields and ripple of the high voltage. As long as this broadening is the same for all spectral lines, our computational aberration correction removes it as well.

An energy mapping fitted to the sideband centroids thus absorbs all aberration terms that depend only on $b$ and $\delta$ \cite{shumanCorrectionSecondorderAberrations1980,guoAutomaticQuantitativeMeasurement2023b}, including higher-order aberrations of the prism and smooth detector nonlinearities \cite{yangUnifyingFrequencyMetrology2025}, and corrects dispersion nonlinearities of arbitrarily high order, limited only by the computational accuracy. In an experiment, these terms are contained in the measured sideband positions and are therefore determined by the correction itself. With $g_0=30$, the cutoff $2g_0E_\mathrm{ph}\approx48$~eV lies just inside the $\pm50$~eV window, so that about 125 sideband orders constrain the energy mapping up to the detector edges, where the energy-dependent aberrations are largest. Because $g_0$ scales with the square root of the optical input power, $g_0\propto\sqrt{P_\mathrm{in}}$, the energy range covered by the sideband comb can be enlarged or reduced simply by adjusting this power, so that the reference can be matched to the energy window of any given measurement.

For the terms that contain $a$, chiefly $(x|a^2)$, the energy mapping provides an accurate energy axis. The mean contribution of these terms only shifts the energy zero, whereas their spread broadens all sidebands equally and is removed on this energy axis by deconvolution as part of the computational aberration correction \cite{gloterImprovingEnergyResolution2003,ishizukaImprovingEnergyResolution2003a}. The correction was applied to the ideal IELS spectrum recorded on an ideal detector, hereafter the ideal case (Fig.~\ref{Fig:3}), and to the practical IELS spectrum, which additionally includes detector rotation, emulated aberrations up to fifth order, and noise, hereafter the practical case (Fig.~\ref{Fig:4} and Table~\ref{Tab:1}). Each row was first deconvolved by Richardson--Lucy iteration~\cite{richardsonBayesianBasedIterativeMethod1972,lucyIterativeTechniqueRectification1974,biggsAccelerationIterativeImage1997}, using the ZLP recorded on the detector as a stationary kernel. While a stationary kernel is used here for deconvolution, a nonstationary kernel can be employed by more advanced computational methods\cite{gloterImprovingEnergyResolution2003} to incorporate the effect of instrument aberrations on the kernel. After deconvolution, the sideband centroids $(x_m,y_m)$ were located and tracked from row to row. The zero order was assigned from the mirror symmetry of the peak heights, $J_N^2=J_{-N}^2$, and from the ZLP recorded on the same detector, whose count-weighted centroid defines $E=0$; each peak thus has the energy

$E_N=NE_\mathrm{ph}$. The energy mapping is a 2D polynomial,
\begin{equation}
  E_\mathrm{cal}(x,y)=\sum_{i=0}^{n_x}\sum_{j=0}^{n_y}\alpha_{ij}\,(x-x_\mathrm{c})^{i}(y-y_\mathrm{c})^{j},
  \label{eq:Emap}
\end{equation}
with $n_y=4$ and with $n_x=3$ in the ideal case and $n_x=5$ in the practical case. All powers of $y$ up to $n_y$ odd as well as even are retained, so that midplane symmetry is not assumed and distortions that are asymmetric about the midplane, such as those caused by detector rotation, are corrected as well. The coefficients $\alpha_{ij}$ were obtained by a least-squares fit to all peaks $(x_m,y_m,E_N)$, and $D\equiv\alpha_{10}$ is the fitted linear dispersion. To remove the centroid bias caused by the nonlinear dispersion, the peak search was repeated on rows resampled with an initial energy mapping before the final fit. Each row was then resampled onto the uniform energy axis $E=D\,(x-x_\mathrm{c})$ while conserving counts:
\begin{equation}
  I_\mathrm{cal}(E,y)=I\bigl(x(E,y),y\bigr)\,\frac{D}{\partial_x E_\mathrm{cal}\bigl(x(E,y),y\bigr)},
  \label{eq:resample}
\end{equation}
where $I(x,y)$ is the recorded intensity per pixel, $I(E,y)$ is the intensity per pixel on the uniformly spaced energy axis, $x(E,y)$ is the inverse mapping of $E(x,y)$ for a given row $y$, and $\partial E/\partial x$ denotes the local energy dispersion.

As the final step of the computational aberration correction, the common broadening due to the terms that contain $a$ was removed by deconvolving $I_\mathrm{cal}(E,y)$ with the ZLP corrected in the same way; this step changes the peak widths but not the energy scale. Details of the peak detection, order assignment, and bias correction, as well as the derivation of Eq.~\eqref{eq:resample}, are given in the Supplementary Information.

The aberrations before correction and the residual errors after correction were quantified by the deviation $\Delta x$ of each sideband from a linear energy axis, in pixels: $\Delta x=x-x_\mathrm{c}-E_N/D$ before correction and $\Delta x=[E_\mathrm{cal}(x,y)-E_N]/D$ after correction, both evaluated at the true sideband positions $(x,y)$ obtained from the traced rays, because the least-squares residual vanishes at the fitted peak positions by construction.

These deviations were fitted with the terms of Eq.~\eqref{eq:xexp} in $b$ and $\delta$, extended to fourth order in $b$ and fifth order in $\delta$,
\begin{equation}
  \Delta x=\sum_{j=0}^{4}\sum_{k=0}^{5}(x|b^{j}\delta^{k})\,b^{j}\delta^{k},
  \label{eq:dfit}
\end{equation}
with $b$ and $\delta$ determined to first order from the detector row $y$ and the sideband energy, respectively.

Table~\ref{Tab:1} lists, for each term, the largest displacement it produces on the detector, in pixels with energy equivalents in parentheses; the coefficients themselves do not depend on the detector position. Before correction, the fitted terms were compared with those included in the simulation [Eq.~\eqref{eq:inject}]. Two entries of Table~\ref{Tab:1} were not obtained from this fit: the ZLP displacement$(x|0)$, taken as the rigid shift of the ZLP centroid, and the broadening due to$(x|a^2)$, which acts identically on all sidebands and was obtained from the traced elastic rays before correction and from the third moment of the deconvolved zero-order line after correction. The ZLP widths were measured on the spectrum summed along$y$. For the ideal case, which contains no terms beyond second order, the fitted higher-order terms indicate the numerical accuracy of the analysis. The residual error after correction is limited by the polynomial order of the energy mapping, the accuracy of the peak reconstruction, and the detector noise.

\noindent\textbf{Simulation of specimen EELS spectra}:

Both simulations use the spectrometer geometry shown in Figure.~\ref{Fig:3}: a $120\text{ keV}$ reference kinetic energy, a uniform-field $90^\circ$ magnetic sector with a $0.10\text{ m}$ bending radius, and a $2048 \times 2048$ detector grid placed on the dispersive imaging plane. Along the dispersive axis, the NiO detector covers a nominal pixel-center energy-loss range of $835.13\text{--}888.89\text{ eV}$ determined by zero-incidence-angle rays, whereas the edges of the $\text{SiO}_2$ detector match the on-axis ray positions at the input endpoints of $5.519\text{ eV}$ and $10.979\text{ eV}$. Mean nominal dispersions, defined as the mean absolute differences between adjacent pixel energy markers along the optical axis, are $26.261\text{ meV/pixel}$ for NiO and $2.666\text{ meV/pixel}$ for $\text{SiO}_2$. The corresponding energy offsets averaged across rows range from $-180.50$ to $-179.80\text{ meV}$ for NiO and from $-563.77$ to $-556.44\text{ meV}$ for $\text{SiO}_2$. Finite ZLP width, source energy convolution, counting statistics, and detector readout noise are omitted.

For the inelastic electron-scattering reference spectra, sideband populations follow $p_n = J_n^2(2\vert{}g\vert{})$ at energy shifts $n\hbar\omega$. Retaining orders above population thresholds of $10^{-5}$ for NiO and $10^{-3}$ for $\text{SiO}_2$ gives $n \in [-1144, +1144]$ ($2289$ orders) and $n \in [-17, +17]$ ($35$ orders), corresponding to center-to-center energy spans of $1830.17\text{ eV}$ and $27.20\text{ eV}$. In the NiO geometry, $70$ sideband orders fall on the active detector area with centroids spanning energy losses of $835.13\text{--}888.89\text{ eV}$; for $\text{SiO}_2$, ray-traced reference sideband widths span $0.326\text{--}0.364\text{ eV}$. Across $41$ transverse positions, sideband centroids are fit to a bivariate polynomial of degree $3$ along the dispersive axis and degree $4$ transversely. For a fixed optical mode and electron trajectory, the phase-matched longitudinal field integral scales as $\vert{}g\vert{} \propto \sqrt{P}$, so $P \propto \vert{}g\vert{}^2$.

For each detector row, we obtain the counts in each calibrated energy bin by differencing cumulative counts across bin boundaries, and then sum the rebinned counts over rows within the common extraction aperture using only native detector columns. We reconstruct the spectrum via Richardson--Lucy deconvolution~\cite{richardsonBayesianBasedIterativeMethod1972,lucyIterativeTechniqueRectification1974,gloterImprovingEnergyResolution2003,egertonElectronEnergyLossSpectroscopy2011} using an energy-dependent detector response matrix derived from ray tracing. Building upon the stationary-kernel approach that effectively captures narrow windows around the zero-loss peak, this generalized response matrix seamlessly extends the deconvolution framework to broader spectral ranges. By accounting for variations in the point-spread function arising from chromatic aberrations and detector effects across energy, it enables consistent and high-fidelity recovery of both sideband intensities and fine spectral structure.

Building on this shared response matrix, the NiO reconstruction runs $100$ iterations on independent input bins, whereas the $\text{SiO}_2$ reconstruction runs $10{,}000$ iterations using independent bins below $9.45\text{ eV}$ and nonnegative cubic $B$-spline basis functions~\cite{deutschHighAccuracyDeconvolution1982} ($0.22\text{ eV}$ knot spacing) above $9.55\text{ eV}$, blended smoothly across the transition with cosine weights. Finally, reconstructed spectral densities are normalized by bin width and a common integrated input area for each benchmark, and accuracy is quantified by the root-mean-square error relative to the peak-normalized, bin-integrated input density.

\medskip

\noindent \textbf{Acknowledgments}:
We gratefully acknowledge the support from the National Natural Science Fund for
Excellent Young Scientists (Overseas) and from Shenzhen International Quantum Academy.
 
\medskip
 
\noindent \textbf{Author contribution}:
Conceptualization, Supervision, Project administration, Funding acquisition: T.L., P.G., Y.Y.
Methodology: C.G., J.L., Y.Y.
Software: C.G., J.L., Y.Y.
Validation: C.G., Y.Y.
Formal analysis: C.G., Y.Y.
Investigation: C.G., J.L., Y.Y.
Resources: T.L., P.G., Y.Y.
Data curation: C.G., J.L., Y.Y.
Visualization: C.G., J.L.
Writing (original draft preparation): C.G., Y.Y.
Writing (review and editing): all authors.
 
\medskip

\noindent \textbf{Competing Interests}: C.G., P.G. and Y.Y. are listed as inventors of patent application no. CN202611834639.9, which develops electron spectrometers and aberration correction based on the approach described in this paper. All other authors declare no competing interests.
 
\noindent \textbf{Data Availability Statement}: The code and data used to produce the plots within this work will be released on the repository \texttt{Zenodo} upon publication of this preprint.
 
\end{footnotesize}

\pretolerance=0
\bigskip
\bibliographystyle{apsrev4-2}

\bibliography{bibliography}
\end{document}